\documentclass[aps,prl,twocolumn,longbibliography]{revtex4-2}
\usepackage{graphicx}
\usepackage{amsmath,amssymb}
\usepackage{bm}
\usepackage{xcolor}
\usepackage[colorlinks,allcolors=blue!60!black]{hyperref}

\newcommand{\Stilde}{\tilde{\bm S}_{2}}
\newcommand{\Sone}{\bm S_{1}}
\newcommand{\aso}{\alpha_{\rm SO}}
\newcommand{\Spar}{S_1^\parallel-\tilde S_2^\parallel}

\begin{document}

\title{Quantum state superconducting diode effect\\ through a pair of Andreev spin qubits}

\author{Bethany~A.~Smithson}
\author{Henry~F.~Legg}
\affiliation{SUPA, School of Physics and Astronomy, University of St Andrews, St Andrews KY16 9SS, UK}

\date{\today}

\begin{abstract}
Superconducting diodes require inversion and time-reversal symmetry to be broken simultaneously. Here, we show that the quantum state of a pair of Andreev spin qubits can itself supply the time-reversal symmetry breaking, with no magnetic field acting on the spins. At fourth order in tunneling, the staggered spin polarization of the two qubits, i.e., the difference between their spin polarizations, shifts the current-phase relation and results in a $\phi_0$ junction, which has no diode effect. Furthermore, we demonstrate that, at eighth order, the coherent exchange of two Cooper pairs turns the same polarization into a critical current asymmetry through a second harmonic and a phase independent current. The effect requires a coherent superposition of the singlet and triplet states and a probe that is faster than the qubit dynamics. The supercurrent nonreciprocity is thus a direct signature of the quantum state of the qubits. The phase bias at which the state is prepared sets the sign of the asymmetry, which oscillates in time between preparation and probe, as in a Ramsey experiment. We find that this quantum state superconducting diode effect is around ten picoamperes for realistic parameters and can reach up to around sixty picoamperes.
\end{abstract}

\maketitle

The superconducting diode effect (SDE) occurs when the critical current of a Josephson junction or bulk superconductor differs between the forward and reverse directions, $I_c^+\neq|I_c^-|$, where $I_c^+$ and $I_c^-$ are the maximum and the minimum of the current-phase relation (CPR)~\cite{Ando2020,Nadeem2023}. Realizing an SDE requires that inversion symmetry and time-reversal symmetry are broken simultaneously~\cite{Daido2022,He2022,Yuan2022,Davydova2022,Legg2022,Banerjee2024,Hasan2025}, as does nonreciprocal transport in the normal state~\cite{Rikken2001,Tokura2018,Legg2022b,Wang2022,Osborne2026}. To date, time-reversal symmetry has been broken by an applied magnetic field~\cite{Ando2020,Baumgartner2022,Pal2022,Legg2022,Legg2023,Hou2023,Angehrn2024,Nikodem2025}, a Meissner field induced by the supercurrent~\cite{Davydova2022}, or the phase bias of a neighboring junction~\cite{Souto2022,Matsuo2023,Pillet2023,Valentini2024,Takeuchi2025}, or intrinsically by the material~\cite{Wu2022,Lin2022,DiezMerida2023,Zhao2023}, a magnetic texture~\cite{Hess2023}, or a single magnetic atom~\cite{Trahms2023}. In quantum dot junctions, a magnetization induced by interactions~\cite{DebnathDutta2025} or a magnetic flux that threads the device~\cite{Souto2022,Zhang2026,Debnath2026,Zhai2026} has been proposed to play this role. In double quantum dots, the flux lets the two critical currents probe inequivalent branches of the many-body ground state~\cite{Zhang2026,Debnath2026} or, via a lossy reservoir, selects a nonreciprocal steady state occupation~\cite{Zhai2026}. In each case, the time-reversal symmetry breaking is a property of the device or its environment.

\begin{figure}[!t]
\centering
\includegraphics{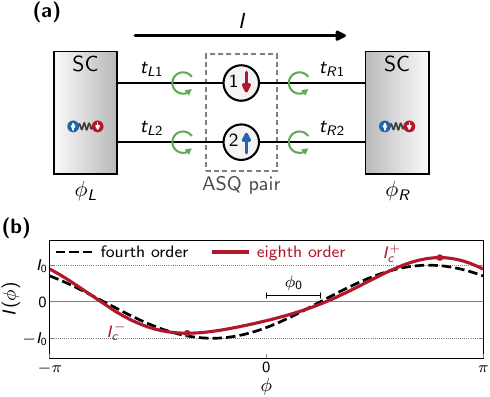}
\caption{{\bf Quantum state superconducting diode effect}: (a) Two quantum dots, each hosting one electron spin, are tunnel coupled to superconducting leads with phases $\phi_L$ and $\phi_R$ and form a pair of Andreev spin qubits (ASQs), here in the product state $|{\downarrow\uparrow}\rangle$. Cooper pairs exchanged between the leads via the dots carry a supercurrent (black arrow), and spin-orbit interaction (SOI) rotates the spin of each tunneling electron (green arrows). (b) Schematic CPR of $|{\downarrow\uparrow}\rangle$ as a frozen state, i.e., a spin state that does not evolve while $\phi=\phi_L-\phi_R$ is swept. At fourth order in tunneling (black dashed), the staggered spin polarization only shifts the CPR by $\phi_0$, with equal critical currents $I_0$ (dotted lines). At eighth order (red), the coherent exchange of two Cooper pairs adds a second harmonic and a phase independent current, such that $I_c^+\neq|I_c^-|$ (dots). The asymmetry is exaggerated for visibility.}
\label{fig:schematic}
\end{figure}

Andreev spin qubits (ASQs) encode quantum information in the spin of a single electron occupying a discrete, subgap Andreev bound state confined to a quantum dot within a Josephson junction~\cite{Chtchelkatchev2003,Padurariu2010,Tosi2019,Hays2020,Prada2020,Hays2021,PitaVidal2023,Bargerbos2023}. Since the same bound state carries the supercurrent, the superconducting phase difference across the junction can be used to control and read out the qubit~\cite{Hays2021,PitaVidal2023}. Conversely, two ASQs can be coupled strongly through their spin dependent supercurrents~\cite{PitaVidal2024}. For two quantum dots coupled in parallel between two superconducting leads, each holding a single electron, a Cooper pair must split between the two dots to cross the junction, and the CPR depends on the joint spin state of the two qubits~\cite{Choi2000,Recher2001,Eldridge2010,Probst2016,Saldana2018,Bouman2020,Spethmann2022,Lotkov2026}. In the presence of spin-orbit interaction (SOI), the qubit state also shifts the CPR in phase~\cite{Spethmann2022} and thus plays the role of the magnetic field in a conventional $\phi_0$ junction~\cite{Buzdin2008,Zazunov2009,Yokoyama2014,Szombati2016}. However, a CPR that is only shifted in phase has equal critical currents in the two directions. This raises the question of whether the qubit state can go beyond such a phase shift and produce a genuine SDE.

Without magnetic fields, the Hamiltonian of the ASQ pair is invariant under time reversal combined with $\phi\to-\phi$. The CPR in thermal equilibrium is therefore odd in $\phi$ for any number of electrons~\cite{He2022,Davydova2022}. The same holds for the CPR of a single energy eigenstate that is followed while $\phi$ is varied slowly, unless two eigenstates exchanged by time reversal cross at $\phi=0$ or $\pi$. Kramers degeneracy enforces such crossings for an odd number of electrons, but not for the two electrons of an ASQ pair, apart from $|T_\pm\rangle$, which carry no current. A diode effect driven by the qubits must therefore rely on a state that is not stationary.

In this work, we show that a coherent superposition of energy eigenstates of a pair of ASQs can by itself produce an SDE, with no magnetic field acting on the spins (see Fig.~\ref{fig:schematic}). At fourth order in tunneling, the staggered spin polarization of the two qubits, i.e., the difference between their spin polarizations along the SOI axis, produces only the anomalous phase shift of Ref.~\citenum{Spethmann2022}. At eighth order, the coherent exchange of two Cooper pairs converts the same polarization, which is maximal for a product state of opposite spins, such that no entanglement is needed, into a critical current asymmetry through a second harmonic and a phase independent current. The phase bias during the preparation sets the sign of the asymmetry, which then oscillates in time, as in a Ramsey experiment. The asymmetry survives a phase excursion that is fast compared with the spin dynamics, is around $10$\,pA for realistic parameters, and can reach up to around $60$\,pA.

\textit{Model}---We consider two quantum dots, $n\in\{1,2\}$, each tunnel coupled to two $s$-wave superconducting leads, $X\in\{L,R\}$ [see Fig.~\ref{fig:schematic}(a)], described by the Hamiltonian~\cite{Spethmann2022}
\begin{align}
H={}&\sum_{n\sigma}\varepsilon\,d^\dagger_{n\sigma}d_{n\sigma}+U_C\sum_n d^\dagger_{n\uparrow}d_{n\uparrow}d^\dagger_{n\downarrow}d_{n\downarrow}+\sum_XH_X\notag\\
&+\sum_{Xnk}\big(t_{Xn}\,c^\dagger_{Xk}U_{Xn}d_n+\mathrm{H.c.}\big),
\label{eq:H}
\end{align}
where $d_n=(d_{n\uparrow},d_{n\downarrow})^T$ annihilates an electron with energy $\varepsilon<0$ on dot $n$, $U_C$ is the on-site Coulomb repulsion, $H_X$ is the BCS Hamiltonian of lead $X$ with a pairing potential of magnitude $\Delta$ and phase $\phi_X$ (see Sec.~S2 of the Supplemental Material, hereafter SM, for details~\cite{SM}), $c_{Xk}=(c_{Xk\uparrow},c_{Xk\downarrow})^T$ annihilates an electron with momentum $k$ in lead $X$, $t_{Xn}>0$ are tunneling amplitudes, and $U_{Xn}\in SU(2)$ is the spin rotation due to SOI. As shown in Ref.~\citenum{Spethmann2022}, the SOI can be gathered into a single rotation, $U=U_{R1}^\dagger U_{R2}U_{L2}^\dagger U_{L1}\equiv e^{i\aso\bm u\cdot\bm\sigma/2}$, with $\bm\sigma$ the vector of Pauli matrices, i.e., the spin rotation of an electron that travels around the loop formed by the dots and the leads, with SOI angle $\aso$ and axis $\bm u$. Here, $\Sone=d_1^\dagger\bm\sigma d_1/2$ is the spin of dot 1 and $\Stilde=\tilde d_2^\dagger\bm\sigma\tilde d_2/2$, with $\tilde d_2=U_{R1}^\dagger U_{R2}d_2$, is the spin of dot 2 in the rotated basis, and $S^\parallel=\bm u\cdot\bm S$. The singlet $|S\rangle$, the triplets $|T_0\rangle$ and $|T_\pm\rangle$, and product states such as $|{\uparrow\downarrow}\rangle$ refer to these two spins, with quantization axis $\bm u$.

We take the limit of large on-site interactions and focus on the regime $\Gamma_X\ll|\varepsilon|\ll\Delta$ of Ref.~\citenum{Spethmann2022}, where $\Gamma_X=\pi\rho_Ft_{X1}t_{X2}$ is the amplitude for exchanging a Cooper pair between lead $X$ and the two dots and $\rho_F$ is the normal density of states per spin. Since quasiparticles in the leads cost an energy of at least $\Delta$, they can be integrated out, as in the superconducting atomic limit~\cite{Meng2009,MartinRodero2011}. This leaves the four spin states $|\sigma\sigma'\rangle$ of the singly occupied dots and the state $|0\rangle$ with both dots empty. Since a Cooper pair is a spin singlet that must split between the dots, lead $R$ couples $|0\rangle$ to $|S\rangle$ and lead $L$ couples it to the rotated singlet $|S_L\rangle=(U^\dagger\otimes\openone)|S\rangle$, such that the effective Hamiltonian of these five states is (see SM, Sec.~S2)
\begin{align}
H_{\rm eff}={}&{-}2|\varepsilon|\sum_{\sigma\sigma'}|\sigma\sigma'\rangle\langle\sigma\sigma'|+\sqrt2\,\big[|\chi(\phi)\rangle\langle0|+\mathrm{H.c.}\big],\notag\\
&\text{where}\quad|\chi(\phi)\rangle=\Gamma_R|S\rangle+\Gamma_Le^{-i\phi}|S_L\rangle,
\label{eq:Hpair}
\end{align}
with $\phi=\phi_L-\phi_R$ and energies measured relative to $|0\rangle$. In other words, the phase difference sets the relative phase of the two singlets into which Cooper pairs are deposited, whereas the SOI sets their overlap, $\langle S|S_L\rangle=\cos(\aso/2)$. Finite $U_C$ and $\Delta$ change the asymmetry derived below at relative orders $|\varepsilon|/U_C$ and $|\varepsilon|/\Delta$, but neither its order in tunneling nor its dependence on the state (see SM, Sec.~S2.4).

Importantly, $|0\rangle$ couples only to the normalized state $|\hat\chi\rangle=|\chi\rangle/\Gamma_\chi$, where
\begin{equation}
\Gamma_\chi^2(\phi)=\Gamma_L^2+\Gamma_R^2+2\Gamma_L\Gamma_R\cos(\aso/2)\cos\phi
\label{eq:norm}
\end{equation}
depends on $\phi$, since the Cooper pairs deposited by the two leads interfere. The three spin states orthogonal to $|\hat\chi\rangle$ therefore remain at energy $-2|\varepsilon|$, whereas $|\hat\chi\rangle$ hybridizes with $|0\rangle$ into the dressed state $\cos\theta_\chi|\hat\chi\rangle-\sin\theta_\chi|0\rangle$, with $\tan2\theta_\chi=\sqrt2\,\Gamma_\chi/|\varepsilon|$. Together, $|0\rangle$ and $|\hat\chi\rangle$ thus form a single Andreev level~\cite{Meng2009,MartinRodero2011}, with the interference of the two leads reduced by $\langle S|S_L\rangle$. After dropping the constant $-2|\varepsilon|$, the effective Hamiltonian of the ASQ pair takes the simple form
\begin{equation}
H_S(\phi)=-\epsilon_\chi(\phi)\,|\hat\chi(\phi)\rangle\langle\hat\chi(\phi)|,
\label{eq:HS}
\end{equation}
where $\epsilon_\chi=\sqrt{\varepsilon^2+2\Gamma_\chi^2}-|\varepsilon|$. This form holds to all orders in $\Gamma_X/|\varepsilon|$. At fourth order in tunneling, Eq.~\eqref{eq:HS} reproduces the exchange Hamiltonian of Ref.~\citenum{Spethmann2022}, with $J=\Gamma^2/|\varepsilon|$ for $\Gamma_L=\Gamma_R\equiv\Gamma$ (see SM, Sec.~S1).

The current operator follows from the Josephson relation, $\hat I=(2e/\hbar)\,\partial_\phi H_{\rm eff}$ with $e>0$ the elementary charge, and, acting on the four spin states, becomes (see SM, Sec.~S3)
\begin{equation}
\hat I(\phi)=-\frac{2e}{\hbar}\Big[\epsilon_\chi'\,|\hat\chi\rangle\langle\hat\chi|+\epsilon_\chi\cos\theta_\chi\big(|\partial_\phi\hat\chi_\perp\rangle\langle\hat\chi|+\mathrm{H.c.}\big)\Big],
\label{eq:Iop}
\end{equation}
where $\epsilon_\chi'=\partial_\phi\epsilon_\chi$ and $|\partial_\phi\hat\chi_\perp\rangle=(1-|\hat\chi\rangle\langle\hat\chi|)\,\partial_\phi|\hat\chi\rangle$ is the part of $\partial_\phi|\hat\chi\rangle$ perpendicular to $|\hat\chi\rangle$. Physically, each Cooper pair that crosses the junction passes through $|0\rangle$, which only the dressed state contains, such that every matrix element of $\hat I$ involves $|\hat\chi\rangle$. The first term is the derivative of the energy and is the only one for an eigenstate of $H_S$. Since lead $R$ deposits Cooper pairs into $|S\rangle$ and lead $L$ into the rotated singlet $|S_L\rangle$, a Cooper pair that crosses the junction can also change the spin state, which gives the second term. The second term is the only one at $\phi=0$ and $\pi$, where the energy is stationary. This term, carried by superpositions of $|\hat\chi\rangle$ with the other spin states, is reduced by $\cos\theta_\chi$ compared with $(2e/\hbar)\,\partial_\phi H_S$, since only the dressed component of such a superposition contains the admixture of $|0\rangle$ that carries the current.

\begin{figure}[t]
\centering
\includegraphics{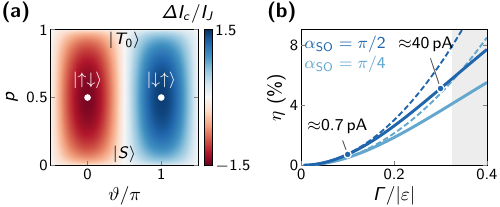}
\caption{{\bf Diode effect of a frozen spin state}: (a) Critical current asymmetry $\Delta I_c\equiv I_c^+-|I_c^-|$, in units of $I_J=2eJ^2/\hbar|\varepsilon|$, for $|\psi\rangle=\sqrt{1-p}\,|S\rangle+e^{i\vartheta}\sqrt{p}\,|T_0\rangle$ versus the triplet weight $p$ and the relative phase $\vartheta$ of the singlet and triplet components. It vanishes for $|S\rangle$, $|T_0\rangle$, and $\vartheta=\pm\pi/2$, and is largest in magnitude for the product states $|{\uparrow\downarrow}\rangle$ and $|{\downarrow\uparrow}\rangle$ (dots), as in Eq.~\eqref{eq:DIc}. (b) Diode efficiency $\eta=\Delta I_c/(I_c^++|I_c^-|)$ of $|{\downarrow\uparrow}\rangle$ versus $\Gamma/|\varepsilon|$ (solid) and its leading order contribution $(3J/4|\varepsilon|)\sin\aso$ (dashed), for $\aso=\pi/4$ (light blue) and $\pi/2$ (dark blue). Dots mark $\Gamma=0.1|\varepsilon|$ and $0.3|\varepsilon|$, with $\Delta I_c$ for $|\varepsilon|=10\,\mu$eV, which the complete protocol raises to approximately $1$\,pA and $60$\,pA. Probing a frozen state requires moving $\phi$ to the probe phase slowly compared with the charge dynamics and quickly compared with the spin dynamics. In the shaded region, the durations that satisfy both conditions span less than a factor of two (see SM, Sec.~S6.2). Parameters: Eqs.~\eqref{eq:HS} and~\eqref{eq:Iop} with $\Gamma_L=\Gamma_R=\Gamma$, $J=\Gamma^2/|\varepsilon|$, and, in (a), $\aso=\pi/2$ and $\Gamma=0.1|\varepsilon|$.}
\label{fig:asymmetry}
\end{figure}

As a first step, we consider the CPR $I_\rho(\phi)=\mathrm{Tr}[\rho\,\hat I(\phi)]$ of a {\it frozen} state, i.e., a spin state $\rho$ held fixed while $\phi$ is varied quickly compared with the spin dynamics but slowly compared with the charge dynamics. The dynamics of the preparation and of the probe follow below. The states $|T_\pm\rangle$ do not couple to $|0\rangle$ and carry no current. Since the total spin component $M=S_1^\parallel+\tilde S_2^\parallel$ is also conserved~\cite{Spethmann2022}, the CPR depends only on the part of $\rho$ in the sector $M=0$, $\rho=\rho_{SS}|S\rangle\langle S|+\rho_{T_0T_0}|T_0\rangle\langle T_0|+(\rho_{ST_0}|S\rangle\langle T_0|+\mathrm{H.c.})$.

\begin{figure*}[t]
\centering
\includegraphics{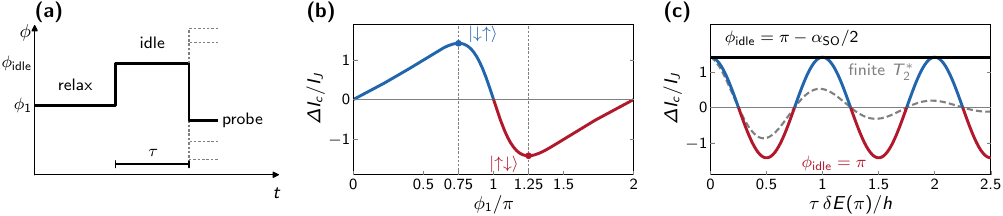}
\caption{{\bf Sign of the diode effect set by the qubit state}: (a) Protocol: relaxation into the ground state at $\phi_1$, idling at $\phi_{\rm idle}$ for a time $\tau$, and probe at the phase $\phi$, which is varied between repetitions (gray dashed), such that $I_c^\pm$ are extrema over repetitions rather than switching currents. (b) Critical current asymmetry $\Delta I_c=I_c^+-|I_c^-|$ of the frozen ground state at $\phi_1$ versus $\phi_1$, with blue (red) for $\Delta I_c>0$ ($\Delta I_c<0$). The sign is set by the phase bias during the preparation and vanishes at $\phi_1=0,\pi$ and is largest in magnitude at $\phi_1=\pi\mp\aso/2$ (dashed gray lines), where the ground state is $|{\downarrow\uparrow}\rangle$ and $|{\uparrow\downarrow}\rangle$, respectively (dots). (c) $\Delta I_c$ versus $\tau$ after preparing $|{\downarrow\uparrow}\rangle$ at $\phi_1=\pi-\aso/2$. For $\phi_{\rm idle}=\phi_1$ (black), the state does not evolve. At $\phi_{\rm idle}=\pi$, the direction of the diode effect oscillates with period $h/\delta E(\pi)$ (blue and red), and pure dephasing with $T_2^*=h/\delta E(\pi)$ damps the oscillation (dashed gray). Parameters: $\Gamma_L=\Gamma_R=0.1|\varepsilon|$, $\aso=\pi/2$, and zero temperature.}
\label{fig:dynamics}
\end{figure*}

\textit{Symmetry requirements}---If the first harmonic dominates, $I(\phi)=I_0\sin(\phi+\phi_0)+\delta I(\phi)$, the extrema are at $\phi_{\rm max}=\pi/2-\phi_0$ and $\phi_{\rm min}=\phi_{\rm max}+\pi$, and to first order in $\delta I$ the critical current asymmetry is given by
\begin{equation}
I_c^+-|I_c^-|=\delta I(\phi_{\rm max})+\delta I(\phi_{\rm min}).
\label{eq:parity}
\end{equation}
In other words, a correction contributes only if it takes the same sign at two phases separated by $\pi$, as does a phase independent current or a second harmonic that is not locked to twice the anomalous phase $\phi_0$.

Here, $H$ is invariant under time reversal $\Theta$ combined with $\phi\to-\phi$, since SOI is time-reversal even and complex conjugation reverses the phase of the pairing potential~\cite{Rasmussen2016}. As such, $\Theta\hat I(\phi)\Theta^{-1}=-\hat I(-\phi)$, and the frozen state CPR satisfies
\begin{equation}
I_\rho(\phi)+I_\rho(-\phi)=\mathrm{Tr}\big[(\rho-\Theta\rho\,\Theta^{-1})\,\hat I(\phi)\big].
\label{eq:TRSrho}
\end{equation}
The part of the CPR that is even in $\phi$ is thus set entirely by the part of the state that changes sign under time reversal. In particular, every time-reversal invariant state has $I_c^+=|I_c^-|$. In the present model, the adiabatic CPR of every eigenstate is also odd, since all energies depend on $\phi$ only via $\cos\phi$ [see Eq.~\eqref{eq:norm}], consistent with Ref.~\citenum{Debnath2026}. Within the $M=0$ sector, the only operator that changes sign under time reversal, i.e., that is linear in the spins, is the staggered polarization $\Spar$, with
\begin{equation}
\langle\Spar\rangle_\rho=2\,\mathrm{Re}\,\rho_{ST_0}.
\label{eq:coherence}
\end{equation}
Populations of $|S\rangle$ and $|T_0\rangle$ therefore never contribute to the even part of the CPR. The staggered polarization is maximal for the product state $|{\uparrow\downarrow}\rangle=(|S\rangle+|T_0\rangle)/\sqrt2$. For $\Gamma_L=\Gamma_R$, exchanging the two leads maps $\phi\to-\phi$ and $|{\uparrow\downarrow}\rangle$ onto $|{\downarrow\uparrow}\rangle$ (see SM, Sec.~S1.1), such that the device itself breaks neither symmetry and the state supplies both. The eigenstates at $\phi=0,\pi$ carry no staggered polarization (see SM, Sec.~S1). A nonzero $\mathrm{Re}\,\rho_{ST_0}$ therefore requires a coherent superposition of these eigenstates, which precesses in time, and a diode effect requires a probe that is faster than this precession.

\textit{Diode effect of a frozen spin state}---At eighth order in tunneling, the coherent exchange of two Cooper pairs between the leads generates two contributions of the type required by Eq.~\eqref{eq:parity} (see SM, Sec.~S4). Physically, $\epsilon_\chi$ depends nonlinearly on $\Gamma_\chi^2(\phi)$, which contains $\cos\phi$, in the same way as the CPR of a highly transmitting channel becomes nonsinusoidal~\cite{Golubov2004}. The first contribution is a second harmonic with the spin structure of the fourth-order current, smaller by the factor $\kappa=-\cos(\aso/2)J/|\varepsilon|$. The second is a phase independent current, $\hat I_{\rm dc}=-(e/\hbar)(J^2/2|\varepsilon|)\sin\aso\,(\Spar)$. Such a current is allowed since the current of a frozen state that is not an eigenstate need not be the derivative of an energy. It stems from the factor $\cos\theta_\chi$ in Eq.~\eqref{eq:Iop}. The frozen state CPR then takes the form
\begin{equation}
I_\rho(\phi)=I_0\big[\sin(\phi+\phi_0)+\kappa\sin(2\phi+\phi_0)\big]+I_{\rm dc},
\label{eq:Irho}
\end{equation}
where $I_0$ and $\phi_0$ are the amplitude and the anomalous phase of the fourth-order CPR, respectively, and $I_{\rm dc}=\langle\hat I_{\rm dc}\rangle_\rho$. Using Eq.~\eqref{eq:parity}, we obtain
\begin{equation}
I_c^+-|I_c^-|=-\frac{3}{2}\,I_J\sin\aso\,\langle\Spar\rangle_\rho,
\label{eq:DIc}
\end{equation}
with $I_J=2eJ^2/\hbar|\varepsilon|$. In other words, the asymmetry of a frozen state is proportional to the staggered polarization, with two thirds stemming from the second harmonic and one third from the phase independent current [see Fig.~\ref{fig:asymmetry}(a)].

For $|{\downarrow\uparrow}\rangle$, we find $I_0=2eJ/\hbar$ and $\phi_0=-\aso/2$, which gives the efficiency $\eta=(3J/4|\varepsilon|)\sin\aso$. For $J\approx0.1\,\mu$eV and $|\varepsilon|\approx10\,\mu$eV, as in Ref.~\citenum{Spethmann2022}, and for $\aso=\pi/2$, we obtain $I_c^+-|I_c^-|\approx0.7$\,pA and $\eta\approx0.7\%$. Beyond weak tunneling, Eqs.~\eqref{eq:HS} and~\eqref{eq:Iop} give $\eta\approx5\%$ and approximately $40$\,pA at $\Gamma=0.3|\varepsilon|$ [see Fig.~\ref{fig:asymmetry}(b)].

\textit{Preparation, sign reversal, and precession}---At the phases $\phi_1=\pi\pm\aso/2$, at which the exchange interaction takes the Ising form proposed for a controlled phase-flip gate~\cite{Spethmann2022}, the two singlets in Eq.~\eqref{eq:Hpair} interfere such that $|\chi(\phi_1)\rangle\propto|S\rangle\pm|T_0\rangle$, i.e., $|{\uparrow\downarrow}\rangle$ or $|{\downarrow\uparrow}\rangle$, to all orders in $\Gamma_X$. Relaxation into the ground state at $\phi_1$ [see Fig.~\ref{fig:dynamics}(a)] therefore prepares a product state, such that the diode effect reverses sign between $\phi_1=\pi-\aso/2$ and $\pi+\aso/2$ [see Fig.~\ref{fig:dynamics}(b)]. This sign reversal survives the complete protocol discussed below, which at zero temperature gives $+1.4$\,pA and $-1.5$\,pA for the two preparations, whereas relaxation at $\phi_1=\pi$ gives only $+0.04$\,pA (see SM, Sec.~S6.3). At the operating coupling, the splitting from the other spin states corresponds to only approximately $1$\,mK. Since $|{\downarrow\uparrow}\rangle$ is the ground state at $\phi_1$ for every $\Gamma$, the pair can instead relax at $\Gamma\approx|\varepsilon|$, where the splitting corresponds to approximately $85$\,mK, before a gate ramps the coupling to its operating value~\cite{PitaVidal2023} (see SM, Sec.~S6.1).

After the preparation, the state evolves at an idle phase $\phi_{\rm idle}$ under $H_S(\phi_{\rm idle})$, with the splitting $\delta E(\phi)=\epsilon_\chi(\phi)\approx2J[1+\cos(\aso/2)\cos\phi]$. At $\phi_{\rm idle}=0,\pi$, the diode effect therefore oscillates about zero at the frequency $\delta E/h$, with periods between approximately $12$ and $70$\,ns, and is damped by dephasing, as in a Ramsey experiment [see Fig.~\ref{fig:dynamics}(c)].

\textit{Phase excursions}---Probing a frozen state requires a phase excursion, i.e., moving the phase difference from $\phi_{\rm idle}$ to the probe phase in a time $T$ that is slow compared with the charge on the dots, $\hbar/|\varepsilon|\approx70$\,ps, but fast compared with the spins. Since the first harmonic exceeds the asymmetry by a factor of order $|\varepsilon|/J$, an accurate asymmetry requires $\hbar/|\varepsilon|\ll T\ll\hbar/\Gamma$. Furthermore, the admixture of $|0\rangle$ carries the phase of the leads, such that the state acquires a geometric phase during the excursion, and the transported asymmetry becomes (see SM, Sec.~S5)
\begin{align}
\Delta I_c^{\rm tr}={}&I_c^+-|I_c^-|\notag\\
&+\lambda\,(\phi_{\rm max}-\phi_{\rm min})\,\big\langle i\big[|S_L\rangle\langle S_L|,\hat I^{(4)}(\phi_{\rm max})\big]\big\rangle_\rho,
\label{eq:DIcgeo}
\end{align}
where $\lambda=J/2|\varepsilon|$, $\hat I^{(4)}$ is the fourth-order current, and $\phi_{\rm max}-\phi_{\rm min}=\pm\pi$ depends on the probe path. For $|{\downarrow\uparrow}\rangle$, the transported asymmetry is approximately $0.5$ or $1.5$ times the frozen state value, i.e., it has the same sign for both paths. Since a given protocol fixes the path, the sign, which carries the effect, is then set by the state alone.

\begin{figure}[t]
\centering
\includegraphics{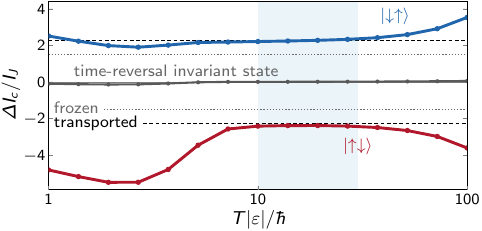}
\caption{{\bf Nonreciprocity after a phase excursion}: Critical current asymmetry $\Delta I_c$ after a smooth phase excursion of duration $T$ from $\phi_{\rm idle}=\pi$ to each probe phase, from the slow current of the full time evolution of Eq.~\eqref{eq:Hpair}, for $|{\downarrow\uparrow}\rangle$ (blue), its time reverse $|{\uparrow\downarrow}\rangle$ (red), and the time-reversal invariant ground state at $\phi=\pi$ (gray). For intermediate durations (shaded), both product states approach the transported asymmetry of Eq.~\eqref{eq:DIcgeo} (dashed), not the frozen state result of Eq.~\eqref{eq:DIc} (dotted), whereas shorter excursions add a background that does not reverse sign. Parameters: $\Gamma_L=\Gamma_R=0.03|\varepsilon|$ and $\aso=\pi/2$, with the dashed and dotted lines for $\Gamma\to0$.}
\label{fig:probe}
\end{figure}

For $\Gamma=0.03|\varepsilon|$, the full time evolution of Eq.~\eqref{eq:Hpair} agrees with Eq.~\eqref{eq:DIcgeo} to within approximately $6\%$ for $T\approx(10\text{--}30)\,\hbar/|\varepsilon|$, whereas the time-reversal invariant ground state at $\phi=\pi$ gives less than $5\%$ of it (see Fig.~\ref{fig:probe}). Here, we evaluate the slow current, i.e., the current without the oscillation at $2|\varepsilon|/h\approx5$\,GHz from a small excitation of the charge. The window of suitable durations spans less than a factor of two above $\Gamma\approx0.3|\varepsilon|$ (see SM, Sec.~S6.2).

For the complete protocol at $\Gamma=0.1|\varepsilon|$ and $|\varepsilon|=10\,\mu$eV, with preparation at $\Gamma=|\varepsilon|$ and $20$\,mK, averaging the current over approximately $0.4$\,ns suppresses the charge oscillation and gives approximately $1$\,pA. At $\Gamma=0.3|\varepsilon|$, where the move to $\phi_{\rm idle}$ must be sudden and the spins precess during any such average, the slow current gives approximately $60$\,pA, i.e., approximately $1.5$ times the frozen state asymmetry [see Eq.~\eqref{eq:DIcgeo}]. This is approximately the maximum, since for larger $\Gamma$ the durations that satisfy both conditions of the probe span less than a factor of two [see Fig.~\ref{fig:asymmetry}(b)]. At $\Gamma=0.2|\varepsilon|$, i.e., $J\approx0.4\,\mu$eV or approximately $100$\,MHz, the slow current gives approximately $11$ to $16$\,pA, depending on the duration of the move to $\phi_{\rm idle}$ (see SM, Sec.~S6.4). These parameters are realistic, since both $\Gamma_X$ and $\varepsilon$ are set by gates, $\Gamma\approx2\,\mu$eV is only twice the value considered in Ref.~\citenum{Spethmann2022}, and $J/|\varepsilon|=0.04$ remains in the regime of weak tunneling. The resulting $J$ is also below the spin dependent coupling of up to $178$\,MHz measured between two ASQs~\cite{PitaVidal2024}.

\textit{Conclusions}---We have shown that the staggered spin polarization of a pair of ASQs produces a critical current asymmetry at eighth order in tunneling, which is necessarily transient and has a sign that is set by the preparation. With single-shot readout and fast manipulation of ASQs~\cite{Hays2021,PitaVidal2023} and near-quantum-limited amplification over several gigahertz~\cite{Macklin2015}, measuring the current of the nonstationary state within approximately a nanosecond, averaged over repeated preparations, is challenging but within reach, in particular near $\Gamma=0.3|\varepsilon|$. Such a measurement would directly reveal the coherent exchange of two Cooper pairs, which is contained neither in the first harmonic nor in the Josephson energy of a spin eigenstate probed in existing experiments~\cite{Hays2021,PitaVidal2023,PitaVidal2024}. Furthermore, the CPR of a frozen state would not average to zero over a period, unlike any CPR derived from an energy. As such, our results establish the quantum state of a qubit pair as a source of the time-reversal symmetry breaking required for supercurrent nonreciprocity.

\begin{acknowledgments}
\textit{Data availability}---The data that support the findings of this article, together with the code that generates all figures and numerical results, are openly available~\cite{Zenodo}.

\textit{AI usage}---We used Claude Opus~5.5, Claude Fable~5.1, and Claude Fable~5.2 for consistency checks, internal review, code development, text editing, and to cross check analytical and numerical results.
\end{acknowledgments}

\bibliography{refs}

\end{document}


\title{Supplemental Material for\\ ``Quantum state superconducting diode effect\\ through a pair of Andreev spin qubits''}
\author{Bethany~A.~Smithson}
\author{Henry~F.~Legg}
\affiliation{SUPA, School of Physics and Astronomy, University of St Andrews, St Andrews KY16 9SS, UK}
\maketitle

In this Supplemental Material (SM), we derive the results of the main text and give the details behind its numbers. Numbers of equations, figures, and sections without the prefix S refer to the main text.

\section{Spin bases, density matrix, and fourth-order results}\label{sec:fourth}

Since the $U_{Xn}$ are unitary, all but one of them can be removed by rotating the spin bases of the leads and of dot 2~\cite{Spethmann2022}, which leaves the rotation $U$ of the main text acting on electrons that tunnel between lead $L$ and dot 1. With respect to $\Sone$ and $\Stilde$ and the quantization axis $\bm u$, the singlet is $|S\rangle=(|{\uparrow\downarrow}\rangle-|{\downarrow\uparrow}\rangle)/\sqrt2$ and the triplets are $|T_0\rangle=(|{\uparrow\downarrow}\rangle+|{\downarrow\uparrow}\rangle)/\sqrt2$, $|T_+\rangle=|{\uparrow\uparrow}\rangle$, and $|T_-\rangle=|{\downarrow\downarrow}\rangle$. Since each low energy state of Eq.~(2) is labeled by the spin state from which it derives, the density matrix $\rho$ of the main text specifies the physical state of the dots and the leads, namely $W\rho W^\dagger$ in terms of the isometry $W(\phi)$ of Sec.~\ref{sec:current}.

As noted in Ref.~\citenum{Spethmann2022}, the total spin component along the SOI axis, $M=S_1^\parallel+\tilde S_2^\parallel$, commutes with $H_{\rm eff}$. This conservation law is not specific to the atomic limit: a common spin rotation about $\bm u$ of the dots and the leads commutes with $U$ and leaves the $s$-wave pairing invariant. The full Hamiltonian $H$ therefore conserves the total spin component along $\bm u$ for any $\Delta$ and $U_C$. In the $M=0$ sector, $\rho$ is specified by the singlet population $\rho_{SS}$, the triplet population $\rho_{T_0T_0}=1-\rho_{SS}$, and the off-diagonal element $\rho_{ST_0}=\langle S|\rho|T_0\rangle$, in terms of which
\begin{align}
\langle\Sone\cdot\Stilde\rangle_\rho&=\tfrac14-\rho_{SS},\label{eq:exp1}\\
\langle(\Sone\times\Stilde)^\parallel\rangle_\rho&=\mathrm{Im}\,\rho_{ST_0},\label{eq:exp2}\\
\langle\Spar\rangle_\rho&=2\,\mathrm{Re}\,\rho_{ST_0}.\label{eq:exp3}
\end{align}
Since $(\Spar)|S\rangle=|T_0\rangle$, the staggered polarization acts as the Pauli matrix $\sigma_x$ in the basis $\{|S\rangle,|T_0\rangle\}$. The division of $\rho_{ST_0}$ into real and imaginary parts relies on the relative phase of $|S\rangle$ and $|T_0\rangle$ fixed above, whereas the staggered polarization of Eq.~\eqref{eq:exp3} does not. The eigenstates at the time-reversal invariant phases are superpositions of $|S\rangle$ and $|T_0\rangle$ with a purely imaginary relative amplitude and therefore carry no staggered polarization. For instance, with $c\equiv\cos(\aso/2)$, $s\equiv\sin(\aso/2)$, and $|S_L\rangle=c|S\rangle-is|T_0\rangle$ (see Sec.~\ref{sec:eighth}), the ground state of Eq.~(4) for $\Gamma_L=\Gamma_R$ is $|\hat\chi(0)\rangle\propto\cos(\aso/4)|S\rangle-i\sin(\aso/4)|T_0\rangle$ at $\phi=0$ and $|\hat\chi(\pi)\rangle\propto\sin(\aso/4)|S\rangle+i\cos(\aso/4)|T_0\rangle$ at $\phi=\pi$. The states orthogonal to these within the $M=0$ sector have the same property.

To identify the processes that generate each harmonic of the CPR, we expand $H_S$ in powers of $\Gamma_X$, $H_S=H^{(4)}+H^{(8)}+\dots$, where a term of order $\Gamma_X^m$ is of order $2m$ in the tunneling amplitudes, since each crossed Andreev process involves two tunneling events. At leading order, $H^{(4)}=-|\chi(\phi)\rangle\langle\chi(\phi)|/|\varepsilon|$ describes a single Cooper pair that is virtually exchanged between the dots and the leads. For $\Gamma_L=\Gamma_R\equiv\Gamma$, we recover the fourth-order result of Ref.~\citenum{Spethmann2022},
\begin{align}
H^{(4)}={}&J\,\Sone\cdot\Stilde+J\,(U^\dagger\Sone U)\cdot\Stilde\notag\\
&+2J\cos\phi\Big[c\Big(\Sone\cdot\Stilde-\frac14\Big)-s\,(\Sone\times\Stilde)^\parallel\Big]\notag\\
&+Js\sin\phi\,\big(\Spar\big),
\label{eq:H4}
\end{align}
where $J=\Gamma^2/|\varepsilon|$ and a constant has been dropped. The first line stems from a Cooper pair that leaves the dots and returns from the same lead and is independent of $\phi$. In contrast, the remaining terms describe a Cooper pair transferred between the leads, which carries the phase factor $e^{\pm i\phi}$. At this order, where the reduction of the off-diagonal matrix elements by $\cos\theta_\chi$ in Eq.~(5) is absent, the current operator is $(2e/\hbar)\,\partial_\phi H^{(4)}$, i.e.,
\begin{align}
\hat I^{(4)}(\phi)={}&\frac{2e}{\hbar}\Big\{2J\Big[c\Big(\frac14-\Sone\cdot\Stilde\Big)+s\,(\Sone\times\Stilde)^\parallel\Big]\sin\phi\notag\\
&+Js\,\big(\Spar\big)\cos\phi\Big\},
\label{eq:I4}
\end{align}
as in Ref.~\citenum{Spethmann2022}. The fourth-order CPR therefore contains only the first harmonic, with an anomalous phase shift set by $\mathrm{Re}\,\rho_{ST_0}$.

\subsection{Exchange of the leads}\label{sec:exchange}

For $\Gamma_L=\Gamma_R$, exchanging the two leads maps $\phi\to-\phi$ and replaces $|\chi(\phi)\rangle$ by $\Gamma(|S_L\rangle+e^{-i\phi}|S\rangle)=e^{-i\phi}|\chi(-\phi)\rangle$ [see Eq.~(2)], i.e., it exchanges the singlets deposited by the two leads. In the basis $\{|S\rangle,|T_0\rangle\}$, the unitary that exchanges them, $P|S\rangle=|S_L\rangle$ and $P|S_L\rangle=|S\rangle$, is
\begin{equation}
P=\begin{pmatrix}c&is\\-is&-c\end{pmatrix},
\end{equation}
which is Hermitian with $P^2=1$, such that $PH_S(\phi)P=H_S(-\phi)$, $P\hat I(\phi)P=-\hat I(-\phi)$, and $I_\rho(-\phi)=-\mathrm{Tr}[P\rho P\,\hat I(\phi)]$. Since $\Spar$ acts as $\sigma_x$, $P(\Spar)P=-(\Spar)$, and $P$ maps $|{\uparrow\downarrow}\rangle$ onto $|{\downarrow\uparrow}\rangle$ up to a phase. We have confirmed numerically that this relation holds for Eq.~(5) at all orders in $\Gamma_X$.

\section{Pair exchange Hamiltonian and closed form solution}\label{sec:pair}

In this section, we derive Eq.~(2) and its solution, Eq.~(4). The lead Hamiltonians are given by
\begin{equation}
H_X=\sum_{k\sigma}\xi_k\,c^\dagger_{Xk\sigma}c_{Xk\sigma}+\sum_k\big(\Delta e^{i\phi_X}c_{Xk\uparrow}c_{X,-k\downarrow}+\mathrm{H.c.}\big),
\label{eq:HX}
\end{equation}
where $\xi_k$ is the normal state energy measured from the Fermi level. Following Ref.~\citenum{Spethmann2022}, we diagonalize $H_X$ by the Bogoliubov transformation $c_{Xk\sigma}=u_k\gamma_{Xk\sigma}+\sigma v_{Xk}\gamma^\dagger_{X,-k,-\sigma}$, where $\sigma=\pm1$ labels spin up and down, $u_k=[(E_k+\xi_k)/2E_k]^{1/2}$, $v_{Xk}=[(E_k-\xi_k)/2E_k]^{1/2}e^{-i\phi_X}$, and $E_k=(\xi_k^2+\Delta^2)^{1/2}$, such that $H_X=\sum_{k\sigma}E_k\gamma^\dagger_{Xk\sigma}\gamma_{Xk\sigma}$ up to a constant.

\subsection{Crossed Andreev coupling}

For $|\varepsilon|,\Gamma_X\ll\Delta$, all states containing a quasiparticle are at least approximately $\Delta$ above the manifold spanned by the singly occupied spin states $|\sigma\sigma'\rangle$ and the empty state $|0\rangle$ (with the leads in the BCS ground state), which differ in energy only by $2|\varepsilon|$. Eliminating the quasiparticle states at second order in $H_T$ generates couplings within this manifold. The amplitude for the two dot electrons to enter lead $X$ as a Cooper pair is obtained by summing over the two orderings of the tunneling events and over the momentum of the intermediate quasiparticle, which gives
\begin{equation}
\langle0|H_{\rm eff}|\sigma\sigma'\rangle=2t_{X1}t_{X2}\sum_k\frac{u_kv_{Xk}^*}{E_k}\,M^X_{\sigma\sigma'}\simeq\Gamma_Xe^{i\phi_X}M^X_{\sigma\sigma'},
\label{eq:app_amp}
\end{equation}
where we have used $u_k|v_{Xk}|=\Delta/2E_k$, replaced $\sum_k\to\rho_F\int d\xi$, and neglected $\varepsilon$ relative to $E_k$ in the energy denominator, which is exact to leading order in $|\varepsilon|/\Delta$. The spin factor $M^X_{\sigma\sigma'}$ projects onto the singlet into which the two electrons combine, $M^R_{\sigma\sigma'}=\sqrt2\langle S|\sigma\sigma'\rangle$ and $M^L_{\sigma\sigma'}=\sqrt2\langle S_L|\sigma\sigma'\rangle$, with $|S_L\rangle=(U^\dagger\otimes\openone)|S\rangle$, since electrons that tunnel between lead $L$ and dot 1 are rotated by $U$. After removing the global phase $e^{i\phi_R}$, this yields Eq.~(2). Local Andreev processes, which place both electrons of a Cooper pair on the same dot, are excluded for $U_C\to\infty$. Elastic cotunneling of a single electron between the dots via a lead is proportional to $\sum_k(u_k^2-|v_{Xk}|^2)/E_k$, which vanishes by particle-hole symmetry and contributes only at relative order $|\varepsilon|/\Delta$ (see Sec.~\ref{sec:robust}). Spin independent energy shifts are absorbed into $\varepsilon$.

\subsection{Closed form solution}

In Eq.~(2), $|0\rangle$ couples only to the normalized state $|\hat\chi(\phi)\rangle=|\chi(\phi)\rangle/\Gamma_\chi(\phi)$, with coupling $\sqrt2\,\Gamma_\chi(\phi)$. The three spin states orthogonal to $|\hat\chi(\phi)\rangle$ are then eigenstates with energy $-2|\varepsilon|$, whereas the remaining $2\times2$ block,
\begin{equation}
\begin{pmatrix}0&\sqrt2\,\Gamma_\chi(\phi)\\\sqrt2\,\Gamma_\chi(\phi)&-2|\varepsilon|\end{pmatrix},
\label{eq:app_block}
\end{equation}
in the basis $\{|0\rangle,|\hat\chi(\phi)\rangle\}$, has eigenvalues $-|\varepsilon|\pm[\varepsilon^2+2\Gamma_\chi^2(\phi)]^{1/2}$. The lower eigenvalue belongs to the low energy manifold of the ASQ pair and is adiabatically connected to $|\hat\chi(\phi)\rangle$. Projecting the four low energy eigenstates onto the spin space and assigning to each eigenstate the exact energy defines the effective spin Hamiltonian of Eq.~(4), which by construction reproduces the exact low energy spectrum. The overlap entering Eq.~(3) is $\langle S|S_L\rangle=\tfrac12\mathrm{Tr}\,U^\dagger=\cos(\aso/2)$.

\subsection{Expansion in the tunneling}

Using $[\varepsilon^2+2x]^{1/2}-|\varepsilon|=x/|\varepsilon|-x^2/2|\varepsilon|^3+\mathcal O(x^3)$ with $x=\Gamma_\chi^2(\phi)$ gives $H^{(4)}=-|\chi(\phi)\rangle\langle\chi(\phi)|/|\varepsilon|$ and Eq.~\eqref{eq:H8full}. To express these in terms of spin operators, we use
\begin{align}
|S\rangle\langle S|&=\tfrac14-\Sone\cdot\Stilde,\\
|S_L\rangle\langle S_L|&=\tfrac14-(U^\dagger\Sone U)\cdot\Stilde,\\
e^{-i\phi}|S_L\rangle\langle S|+\mathrm{H.c.}&=2\cos\phi\Big[c\Big(\tfrac14-\Sone\cdot\Stilde\Big)\notag\\
&\hspace{-2em}+s\,(\Sone\times\Stilde)^\parallel\Big]-s\sin\phi\,\big(\Spar\big),
\label{eq:app_ids}
\end{align}
which follow from $U=c+2is\,\bm u\cdot\Sone$ and the spin-$1/2$ identity $S^a_1S^b_1=\tfrac14\delta_{ab}+\tfrac i2\epsilon_{abc}S_1^c$. Inserting Eq.~(2) into $H^{(4)}$ and using Eq.~\eqref{eq:app_ids} yields Eq.~\eqref{eq:H4} with $J=\Gamma^2/|\varepsilon|$. For $\Gamma_L\neq\Gamma_R$, the three terms are multiplied by $\Gamma_R^2/|\varepsilon|$, $\Gamma_L^2/|\varepsilon|$, and $\Gamma_L\Gamma_R/|\varepsilon|$, respectively. At eighth order, the second harmonic of $\Gamma_\chi^2(\phi)|\chi(\phi)\rangle\langle\chi(\phi)|$ stems from the product of $2\Gamma_L\Gamma_R\,c\cos\phi$ in $\Gamma_\chi^2(\phi)$ with $\Gamma_L\Gamma_R(e^{-i\phi}|S_L\rangle\langle S|+\mathrm{H.c.})$, such that
\begin{equation}
H^{(8)}_{2\phi}=\frac{c\,\Gamma_L^2\Gamma_R^2}{2|\varepsilon|^3}\big(e^{-2i\phi}|S_L\rangle\langle S|+\mathrm{H.c.}\big),
\label{eq:app_H8}
\end{equation}
which, together with Eq.~\eqref{eq:app_ids} at $2\phi$, gives Eq.~\eqref{eq:H8}. All terms in $H_S(\phi)$ are built from $|S\rangle$ and $|S_L\rangle$, which both belong to the $M=0$ sector. As such, the only operator linear in the spins that appears is $\Spar$.

\subsection{Robustness of the asymmetry beyond the atomic limit}\label{sec:robust}

Since the asymmetry is a small difference between two larger currents, a correction to the CPR must be assessed by its effect on the asymmetry itself. Three properties constrain this effect for the full Hamiltonian $H$, for any $\Delta$ and $U_C$. First, since $M$ is conserved (see Sec.~\ref{sec:fourth}), $\mathrm{Re}\,\rho_{ST_0}$ remains the only quantity of a state that is odd under time reversal in the $M=0$ sector. By Eq.~(7), any asymmetry of the frozen state CPR is therefore odd in $\mathrm{Re}\,\rho_{ST_0}$. Second, a second harmonic requires the net transfer of two Cooper pairs between the leads, i.e., at least eight tunneling events. Third, below eighth order the frozen state current is the derivative of the effective Hamiltonian, since processes of second order in $H_T$, in which an electron tunnels between a dot and a lead and back, are spin independent. Both the second-order effective Hamiltonian and the second-order part of $A$ in Eq.~\eqref{eq:app_IvsdH} are therefore proportional to the identity on the spin states. As such, the commutator in Eq.~\eqref{eq:app_IvsdH} first contributes at eighth order. Up to sixth order, the frozen state CPR therefore consists of a first harmonic only and shows no diode effect for any state [see Eq.~(6)]. Finite $\Delta$ and $U_C$ thus change the coefficient of Eq.~(10), but neither its order in tunneling nor its dependence on the state.

For finite $U_C$, we compute the coefficient of Eq.~(10) in the superconducting atomic limit, $\Delta\to\infty$, in which each lead induces both local and crossed pairing on the dots~\cite{Meng2009,MartinRodero2011}. We diagonalize the eight even parity states of the two dots and evaluate the frozen state CPR with the isometry of Sec.~\ref{sec:current}. For $U_C\geq100|\varepsilon|$, the asymmetry of $|{\downarrow\uparrow}\rangle$ differs from the result of Eqs.~(4) and~(5) by $-1.5\,|\varepsilon|/U_C$ in relative terms, at both $\Gamma=0.03|\varepsilon|$ and $0.1|\varepsilon|$, and by at most $6\%$ down to $U_C=10|\varepsilon|$. For $U_C\approx1$\,meV and $|\varepsilon|\approx10\,\mu$eV, the correction is therefore approximately $1.5\%$.

For finite $\Delta$, elastic cotunneling of single electrons between the dots and intermediate states of the eighth-order processes that contain two quasiparticles both enter at relative order $|\varepsilon|/\Delta$. To obtain the resulting coefficient, we replace each lead by the surrogate model of Ref.~\citenum{Baran2023}, i.e., discrete levels with on-site pairing, with energies and couplings chosen to reproduce a BCS continuum of bandwidth $10\Delta$. We diagonalize $H$ for $U_C\to\infty$ in the sector of even parity and $M=0$ and evaluate the frozen state CPR with the isometry of Sec.~\ref{sec:current}. Since normal tunneling shifts the charge excitation energy, we compare at the same values of $|\varepsilon|$ and $J$, both taken from the computed spectrum. The asymmetry vanishes for $|S\rangle$, $|T_0\rangle$, and $\vartheta=\pi/2$ and follows $\sqrt{p(1-p)}\cos\vartheta$ to within $0.5\%$. The magnitude of the asymmetry exceeds the result of Eqs.~(4) and~(5) by approximately the factor $1+2|\varepsilon|/\Delta$ for $|\varepsilon|/\Delta\lesssim0.05$ and $\Gamma=0.1|\varepsilon|$. At $|\varepsilon|/\Delta=0.1$ and $\aso=\pi/2$, the excess is $18\%$ to $21\%$ for $\Gamma=0.03|\varepsilon|$ to $0.1|\varepsilon|$, compared with $11\%$ for $\aso=\pi/4$ at $\Gamma=0.1|\varepsilon|$. Results for three and four levels per lead agree to within $1\%$.

\section{Current operator of the dressed spin states}\label{sec:current}

The low energy states of Eq.~(2) are obtained from the spin states by the isometry $W(\phi)$, which maps $|\hat\chi\rangle$ onto the dressed state $|\tilde\chi\rangle=\cos\theta_\chi|\hat\chi\rangle-\sin\theta_\chi|0\rangle$ and leaves the three spin states orthogonal to $|\hat\chi\rangle$ unchanged. By construction, $W^\dagger H_{\rm eff}W=H_S-2|\varepsilon|$, and the current operator acting on the spin labels is $\hat I=(2e/\hbar)\,W^\dagger(\partial_\phi H_{\rm eff})W$, with $e>0$ the elementary charge. Differentiating $W^\dagger H_{\rm eff}W$ and using $H_{\rm eff}W=W(H_S-2|\varepsilon|)$, we find
\begin{equation}
\frac{2e}{\hbar}\,\partial_\phi H_S=\hat I-\frac{2e}{\hbar}\,[A,H_S],
\label{eq:app_IvsdH}
\end{equation}
where $A=W^\dagger\partial_\phi W$ is anti-Hermitian. In other words, $\hat I$ and $(2e/\hbar)\,\partial_\phi H_S$ differ by a commutator with $H_S$, which has no diagonal matrix elements in the eigenbasis of $H_S$, in accordance with the Hellmann--Feynman theorem, but modifies the matrix elements between different eigenstates. Evaluating $A$ explicitly gives
\begin{align}
A={}&(1-\cos\theta_\chi)\Big[|\hat\chi\rangle\langle\partial_\phi\hat\chi_\perp|-|\partial_\phi\hat\chi_\perp\rangle\langle\hat\chi|\notag\\
&-(1+\cos\theta_\chi)\,\langle\hat\chi|\partial_\phi\hat\chi\rangle\,|\hat\chi\rangle\langle\hat\chi|\Big],
\label{eq:app_A}
\end{align}
and inserting Eq.~\eqref{eq:app_A} into Eq.~\eqref{eq:app_IvsdH} yields Eq.~(5).

\section{Eighth-order current-phase relation}\label{sec:eighth}

Since the fourth-order CPR contains only the first harmonic, a diode effect relies on the next term in the expansion of Eqs.~(4) and~(5), which is of eighth order in tunneling. The eighth-order Hamiltonian is given by
\begin{equation}
H^{(8)}=\frac{\Gamma_\chi^2(\phi)}{2|\varepsilon|^3}\,|\chi(\phi)\rangle\langle\chi(\phi)|.
\label{eq:H8full}
\end{equation}
Since both $\Gamma_\chi^2(\phi)$ and $|\chi(\phi)\rangle\langle\chi(\phi)|$ contain terms proportional to $e^{\pm i\phi}$, their product contains a second harmonic, $e^{\pm2i\phi}$. This second harmonic corresponds to the coherent virtual exchange of two Cooper pairs between the leads, in which a Cooper pair formed from the two dot electrons enters lead $R$, a Cooper pair from lead $L$ refills the dots, and the sequence is repeated. For $\Gamma_L=\Gamma_R$, the second harmonic part of Eq.~\eqref{eq:H8full} can be written as
\begin{align}
H^{(8)}_{2\phi}={}&-\frac{cJ^2}{2|\varepsilon|}\Big\{2\cos2\phi\Big[c\Big(\Sone\cdot\Stilde-\frac14\Big)\notag\\
&-s\,(\Sone\times\Stilde)^\parallel\Big]+s\sin2\phi\,\big(\Spar\big)\Big\},
\label{eq:H8}
\end{align}
which is the phase dependent part of Eq.~\eqref{eq:H4} evaluated at $2\phi$ and multiplied by $-cJ/2|\varepsilon|$.

The current operator at the same order follows from Eq.~(5), in which the reduction of the coherent matrix elements by $\cos\theta_\chi\approx1-\Gamma_\chi^2/4\varepsilon^2$ contributes at the same order as Eq.~\eqref{eq:H8full}. With $|\partial_\phi\hat\chi_\perp\rangle\langle\hat\chi|=(1-|\hat\chi\rangle\langle\hat\chi|)\,\partial_\phi|\chi\rangle\langle\chi|/\Gamma_\chi^2$, the correction to $(2e/\hbar)\,\partial_\phi H_S$ at eighth order is $(2e/\hbar)[\Gamma_\chi^2\,\partial_\phi(|\chi\rangle\langle\chi|)-\partial_\phi(\Gamma_\chi^2)|\chi\rangle\langle\chi|]/4|\varepsilon|^3$, which together with $(2e/\hbar)\,\partial_\phi H^{(8)}$ gives
\begin{equation}
\hat I^{(8)}=\frac{2e}{\hbar}\,\frac{3\Gamma_\chi^2\,\partial_\phi\big(|\chi\rangle\langle\chi|\big)+\partial_\phi\big(\Gamma_\chi^2\big)|\chi\rangle\langle\chi|}{4|\varepsilon|^3}.
\label{eq:I8full}
\end{equation}
This differs from $(2e/\hbar)\,\partial_\phi H^{(8)}$ only in the relative weight of the two terms.

For $\Gamma_L=\Gamma_R$, where $\Gamma_\chi^2=2\Gamma^2(1+c\cos\phi)$ and $|\chi\rangle\langle\chi|=\Gamma^2(|S\rangle\langle S|+|S_L\rangle\langle S_L|+e^{i\phi}|S\rangle\langle S_L|+e^{-i\phi}|S_L\rangle\langle S|)$, Eq.~\eqref{eq:I8full} contains two contributions of the type required by Eq.~(6). The first is the second harmonic, which coincides with that of $(2e/\hbar)\,\partial_\phi H^{(8)}$ and is given by
\begin{equation}
\hat I^{(8)}_{2\phi}(\phi)=\kappa\,\hat I^{(4)}(2\phi),
\label{eq:I8}
\end{equation}
where $\kappa=-\cos(\aso/2)\,J/|\varepsilon|$. In other words, the second harmonic has precisely the spin structure of the first harmonic, with an amplitude smaller by the factor $|\kappa|\sim J/|\varepsilon|$. The second is a current that does not depend on the phase difference. The phase independent parts of the two terms cancel when they enter with equal weight, as in $(2e/\hbar)\,\partial_\phi H^{(8)}$, but not with the weights of Eq.~\eqref{eq:I8full}, which leaves $(2e/\hbar)(c\,\Gamma^4/2|\varepsilon|^3)\,i(|S\rangle\langle S_L|-|S_L\rangle\langle S|)$. With $|S_L\rangle=c|S\rangle-is|T_0\rangle$, which follows from $U=c+2is\,\bm u\cdot\Sone$ and $S_1^\parallel|S\rangle=|T_0\rangle/2$, we obtain $i(|S\rangle\langle S_L|-|S_L\rangle\langle S|)=-s(|S\rangle\langle T_0|+|T_0\rangle\langle S|)$, which equals $-s(\Spar)$ within the $M=0$ sector, such that
\begin{equation}
\hat I_{\rm dc}=-\frac{I_J}{4}\,\sin\aso\,\big(\Spar\big),
\label{eq:Idc}
\end{equation}
with $I_J=2eJ^2/\hbar|\varepsilon|$ as in Eq.~(10). Such a phase independent current is allowed, since the current of a frozen state that is not an eigenstate need not be the derivative of an energy. It stems from the reduced off-diagonal matrix elements in Eq.~(5) and is odd under time reversal, as required by Eq.~(7). 

For $\aso=0$, the phase independent current vanishes, whereas the second harmonic remains but is locked to the first harmonic with $\phi_0=0$ and does not contribute to the asymmetry [see Eq.~(6)]. The eighth-order terms also renormalize the first harmonic at relative order $J/|\varepsilon|$, which does not affect the asymmetry at leading order. We have confirmed Eqs.~\eqref{eq:H8full} and~\eqref{eq:I8full}, also for $\Gamma_L\neq\Gamma_R$, and with them Eqs.~\eqref{eq:I8} and~\eqref{eq:Idc}, by an independent Schrieffer--Wolff expansion of Eq.~(2) to eighth order in tunneling with the Pymablock package~\cite{ArayaDay2025}.

Combining Eqs.~\eqref{eq:I4},~\eqref{eq:I8}, and~\eqref{eq:Idc}, the CPR of a frozen state takes the form of Eq.~(9), where $I_0=(A_1^2+B_1^2)^{1/2}$ and $\tan\phi_0=B_1/A_1$, with $A_1=(4eJ/\hbar)[c(\tfrac14-\langle\Sone\cdot\Stilde\rangle_\rho)+s\langle(\Sone\times\Stilde)^\parallel\rangle_\rho]$ and $B_1=(2eJ/\hbar)\,s\langle\Spar\rangle_\rho$ [see Eqs.~\eqref{eq:exp1}--\eqref{eq:exp3}]. Physically, the second harmonic takes the same value, $\kappa I_0\sin\phi_0$, at the maximum and at the minimum of the first harmonic, which are separated by $\pi$ in phase. Whenever $\phi_0\neq0,\pi$, it therefore shifts both critical currents by the same amount and in the same direction, as does the phase independent current. Using Eq.~(6), we find $I_c^\pm=\pm I_0+\kappa I_0\sin\phi_0+I_{\rm dc}$, which gives Eq.~(10). For a pure state $|\psi\rangle=\sqrt{1-p}\,|S\rangle+e^{i\vartheta}\sqrt p\,|T_0\rangle$, Eq.~(10) becomes $I_c^+-|I_c^-|=-3I_J\sin\aso\sqrt{p(1-p)}\cos\vartheta$, in close agreement with the full result of Eqs.~(4) and~(5) [see Fig.~2(a)].

\section{Geometric phase during a phase excursion}\label{sec:geo}

During a phase excursion of duration $T$ with $\hbar/|\varepsilon|\ll T\ll\hbar/\delta E$, the physical state remains in the low energy subspace and follows it adiabatically, whereas the dynamics generated by $H_S$ within the subspace can be neglected. Writing the state as $W(\phi)|\psi(\phi)\rangle$, adiabatic transport requires $\partial_\phi|\psi\rangle=-A|\psi\rangle$, with $A$ given by Eq.~\eqref{eq:app_A}. To leading order in $\Gamma_X$, $A=(|\chi\rangle\langle\partial_\phi\chi|-|\partial_\phi\chi\rangle\langle\chi|)/4\varepsilon^2$. Using $H^{(4)}=-|\chi\rangle\langle\chi|/|\varepsilon|$, this can be written for $\Gamma_L=\Gamma_R$ as
\begin{equation}
A=\frac{i\lambda}{2}\big(|S_L\rangle\langle S_L|-|S\rangle\langle S|\big)-\frac{i}{4|\varepsilon|}\,H^{(4)}(\phi),
\label{eq:app_Alead}
\end{equation}
where $\lambda=J/2|\varepsilon|$ is the weight of $|0\rangle$ in the dressed state derived from $|S_L\rangle$. Since this admixture carries the phase of lead $L$, the state acquires a geometric phase $\lambda(\phi-\phi_{\rm idle})$ on its component along $|S_L\rangle$, which grows with the length of the excursion. The transported CPR is therefore not periodic in $\phi$. The two critical currents then depend on whether $\phi_{\rm max}$ is above or below $\phi_{\rm min}$ along the probe path.

Integrating the transport equation from $\phi_{\rm idle}$ to $\phi$ to first order in $\lambda$ gives $|\psi(\phi)\rangle=(1-X)|\psi\rangle$, where $|\psi\rangle$ is the state at $\phi_{\rm idle}$ and
\begin{equation}
X=i\lambda(\phi-\phi_{\rm idle})|S_L\rangle\langle S_L|+\frac{i\lambda}{2}\big[\mathcal M(\phi)-\mathcal M(\phi_{\rm idle})\big],
\label{eq:app_X}
\end{equation}
with $\mathcal M(\phi)=(\hbar/2eJ)\,\hat I^{(4)}(\phi)$, such that the transported current is $\mathrm{Tr}[\rho\,\hat I(\phi)]+\mathrm{Tr}\{\rho\,[X,\hat I^{(4)}(\phi)]\}$. The term $\mathcal M(\phi)$ commutes with $\hat I^{(4)}(\phi)$ and drops out. The term $\mathcal M(\phi_{\rm idle})$ is a fixed rotation of the initial state, which only modifies the first harmonic and therefore cancels in Eq.~(6). Finally, the term proportional to $\phi-\phi_{\rm idle}$ multiplies a first harmonic, which takes opposite values at $\phi_{\rm max}$ and $\phi_{\rm min}=\phi_{\rm max}\pm\pi$, such that only $\phi_{\rm max}-\phi_{\rm min}$ remains in Eq.~(6), which gives Eq.~(11).

We have confirmed Eq.~(11) by integrating the transport equation numerically for a range of states and probe phases. For $|{\downarrow\uparrow}\rangle$ and $\aso=\pi/2$, Eq.~(11) gives $\Delta I_c^{\rm tr}=I_J(3/2\mp\pi/4)$, where the upper sign holds for $\phi_{\rm max}$ above $\phi_{\rm min}$, i.e., $0.48$ and $1.52$ times the frozen state value. For probes that start at $\phi_{\rm idle}=0,\pi$, the transported asymmetry still vanishes for time-reversal invariant states and reverses sign under time reversal of the state.

The response does not depend on how the phase difference is distributed between the two leads. Attaching the fraction $q$ of the phase difference to lead $R$, $|\chi_q\rangle=e^{iq\phi}|\chi\rangle$, is a time-dependent gauge transformation, $U_q=\operatorname{diag}(e^{-iq\phi},1,1)$ in the basis $\{|0\rangle,|S\rangle,|T_0\rangle\}$, under which $H_q=U_qH_{\rm eff}U_q^\dagger+\hbar q\dot\phi\,|0\rangle\langle0|$. With $Q=W^\dagger|0\rangle\langle0|W$, the connection becomes $A_q=A-iqQ$, whereas the additional term in $H_q$ contributes $-iqQ|\psi\rangle$ to $\partial_\phi|\psi\rangle$. The two cancel, which leaves $\partial_\phi|\psi\rangle=-A|\psi\rangle$ in every gauge.

\section{Preparation, phase excursions, and complete protocol}\label{sec:real}

\subsection{Preparation at finite temperature}\label{sec:prep}

For $J\approx0.1\,\mu$eV and $\aso=\pi/2$, the splitting of $|{\downarrow\uparrow}\rangle$ from the other spin states at $\phi_1=\pi-\aso/2$ is $\delta E\approx2Js^2\approx0.1\,\mu$eV, which corresponds to approximately $1$\,mK. At an electron temperature $T_{\rm el}$, relaxation at $\phi_1$ instead prepares the thermal mixture of the four spin states, in which $|{\downarrow\uparrow}\rangle$ is lowered by $\delta E$ and the remaining three states are degenerate. Since $|{\uparrow\downarrow}\rangle$ has the opposite polarization and $|T_\pm\rangle$ none, the thermal state has $\langle\Spar\rangle$ reduced by the factor $(e^{\delta E/k_BT_{\rm el}}-1)/(e^{\delta E/k_BT_{\rm el}}+3)$ relative to the pure state, which is $0.03$ at $10$\,mK. Since Eq.~(10) is linear in $\rho$, the diode effect is reduced by the same factor. The product state $|{\downarrow\uparrow}\rangle$ is, however, the exact ground state at $\phi_1$ for every $\Gamma$, with the splitting $\epsilon_\chi(\phi_1)=[\varepsilon^2+4\Gamma^2s^2]^{1/2}-|\varepsilon|$, which reaches $2.2\,\mu$eV ($26$\,mK) for $\Gamma=0.5|\varepsilon|$ and $7.3\,\mu$eV ($85$\,mK) for $\Gamma=|\varepsilon|$, where the thermal factor at $10$\,mK is $0.76$ and $0.999$, respectively. The coupling can then be reduced to its operating value at fixed $\phi_1$, for instance by a gate~\cite{PitaVidal2023}. Since $|{\downarrow\uparrow}\rangle$ remains an eigenstate throughout, this ramp transports it adiabatically for any duration longer than the charge timescale: we find a fidelity above $0.9999$ for ramps longer than $10\hbar/|\varepsilon|$ (see Sec.~\ref{sec:numerics}). The relaxation itself requires a mechanism that does not conserve $M$, such as spin relaxation via SOI and phonons, on a timescale short compared with the preparation time. Spin lifetimes of tens of microseconds have been measured for ASQs~\cite{Hays2021}.

The subsequent move from $\phi_1$ to $\phi_{\rm idle}$ can be sudden compared with the charge dynamics, since the weight of $|0\rangle$ in the dressed state differs little between $\phi_1$ and $\pi$. For $\Gamma=0.1|\varepsilon|$, a sudden move excites only $0.1\%$ of the population and changes the subsequent asymmetry by only $2\%$ compared with an ideal initialization at $\pi$, whereas a ramp of $10\hbar/|\varepsilon|$, during which the spins precess, reduces it by $23\%$.

\subsection{Response to phase excursions}\label{sec:excursion}

If the phase difference is changed faster than $\hbar/|\varepsilon|$, the charge on the dots cannot follow. The current immediately after such a jump contains only the first harmonic, since $\partial_\phi H_{\rm eff}$ contains only $e^{\pm i\phi}$ [see Eq.~(2)], such that its asymmetry vanishes. The state is then a superposition of the low energy states and the excited charge state at the probe phase. The slow current (see Sec.~\ref{sec:numerics}) discards the off-diagonal elements of the density matrix between the two in the eigenbasis at the probe phase. Since this basis depends on the probe phase, the asymmetry of the slow current after a sudden jump differs from that of the frozen state. The second harmonic and the phase independent current of Sec.~\ref{sec:eighth} are recovered only if the admixture of $|0\rangle$ follows the phase difference adiabatically, in which case the charge is not excited and the slow current is the full current.

For excursions shorter than approximately $5\hbar/|\varepsilon|$, the excited charge adds a part of the CPR that does not reverse sign with the state (see Fig.~4). For $\Gamma=0.03|\varepsilon|$, it lowers the asymmetry of $|{\downarrow\uparrow}\rangle$ by up to approximately $17\%$ and raises that of $|{\uparrow\downarrow}\rangle$ by up to a factor of $2.4$. In the same range, the time-reversal invariant ground state at $\phi=\pi$ acquires a small asymmetry, at most approximately $-0.14$ in units of $I_J$, since an excursion of finite duration runs in one direction in time and is therefore not mapped onto itself by time reversal. Once the excursion is adiabatic for the charge, $T\gtrsim7\hbar/|\varepsilon|$, this asymmetry stays below $0.015$ throughout the shaded region of Fig.~4. For longer excursions, the spins precess by the angle $\delta E\,T/\hbar$. Since the first harmonic exceeds the asymmetry by a factor of order $|\varepsilon|/J$, this precession changes the asymmetry at relative order $(\delta E\,T/\hbar)^2|\varepsilon|/J\sim(\Gamma T/\hbar)^2$. Consistent with this, doubling the duration from $T=20$ to $40\,\hbar/|\varepsilon|$ changes the asymmetry of $|{\downarrow\uparrow}\rangle$ by $7\%$, $18\%$, $31\%$, and $45\%$ for $\Gamma/|\varepsilon|=0.03$, $0.05$, $0.07$, and $0.1$, respectively.

We define the excursion window as the first range of consecutive durations, in order of increasing $T$, over which the asymmetries of both $|{\downarrow\uparrow}\rangle$ and $|{\uparrow\downarrow}\rangle$ stay within $30\%$ of their adiabatically transported values at the same $\Gamma$ (see Sec.~\ref{sec:geo}). We require both, since the part that does not reverse sign with the state can bring one of them close to the transported value by cancellation. Later ranges, in which the spin precession carries the asymmetry back through the transported value, are excluded. The window spans a factor of $2.9$, $2.0$, $2.7$, and $2.0$ in $T$ for $\Gamma/|\varepsilon|=0.1$, $0.2$, $0.25$, and $0.3$, but only $1.6$, $1.3$, and $1.2$ for $\Gamma/|\varepsilon|=0.35$, $0.4$, and $0.45$. It shrinks to a single duration of our grid at $\Gamma=0.5|\varepsilon|$ and $0.6|\varepsilon|$ and is absent at $0.7|\varepsilon|$. Above $\Gamma\approx0.3|\varepsilon|$, the window therefore spans less than a factor of two and no longer contains $T=10\,\hbar/|\varepsilon|$, which we take as the limit of a frozen state probe [see Fig.~2(b)]. For $\Gamma=0.1|\varepsilon|$ and $T\approx10\,\hbar/|\varepsilon|$, i.e., approximately $0.7$\,ns for $|\varepsilon|\approx10\,\mu$eV, the deviation is approximately $2\%$ for $|{\downarrow\uparrow}\rangle$ and $14\%$ for $|{\uparrow\downarrow}\rangle$. Since the geometric term is not linear in $\rho$, Eq.~(10) gives the magnitude of the transported asymmetry only up to a factor of order one that depends on the probe.

\subsection{Complete protocol at one operating point}\label{sec:complete}

To replace the slow current by a quantity defined through the time dependence of the current, we hold the phase difference at the probe phase $\phi$ after the excursion and average the full current,
\begin{equation}
\bar I(\phi)=\int_0^{\tau_{\rm av}}dt\,K(t)\,I(\phi,t),
\label{eq:Iavg}
\end{equation}
where $I(\phi,t)=(2e/\hbar)\langle\Psi(t)|\partial_\phi H_{\rm eff}|\Psi(t)\rangle$ is the current a time $t$ after the end of the excursion and $K(t)=[1-\cos(2\pi t/\tau_{\rm av})]/\tau_{\rm av}$ is a Hann window of duration $\tau_{\rm av}$. The average suppresses the off-diagonal elements with the excited charge state, which oscillate at approximately $2|\varepsilon|/\hbar$, for $\tau_{\rm av}\gtrsim2\pi\hbar/|\varepsilon|$, whereas the spins precess during the average as during the excursion. It therefore reproduces the slow current only for $\hbar/|\varepsilon|\ll\tau_{\rm av}\ll\hbar/\Gamma$. For $\Gamma=0.03|\varepsilon|$ and $T=10\,\hbar/|\varepsilon|$, the averaged asymmetry is within approximately $13\%$ of that of the slow current for $\tau_{\rm av}\approx0.6$--$1.1$\,ns at $|\varepsilon|=10\,\mu$eV. For $\Gamma=0.1|\varepsilon|$, the two conditions can no longer be met together. At $\tau_{\rm av}=2\pi\hbar/|\varepsilon|\approx0.4$\,ns, the averaged asymmetry is $1.4$ times that of the slow current, but it retains its sign and its symmetry: the time-reversal invariant ground state gives less than $3\%$ of it.

\begin{table}[tb]
\caption{Critical current asymmetry at each stage of the protocol, for $\Gamma=0.1|\varepsilon|$, $|\varepsilon|=10\,\mu$eV, and $\aso=\pi/2$, which gives $J=0.1\,\mu$eV. Stages 1 and 2 give the frozen state asymmetry of the closed form solution, Eqs.~(4) and~(5); stages 3--5 follow from the full time evolution of Eq.~(2). The durations are given in units of $\hbar/|\varepsilon|\approx70$\,ps.}
\label{tab:protocol}
\begin{ruledtabular}
\begin{tabular}{@{}lr@{}}
Stage & $I_c^+-|I_c^-|$ (pA)\\
\hline
1. Frozen state $|{\downarrow\uparrow}\rangle$ at $T_{\rm el}=0$ & $+0.69$\\
2. Thermal state ($\Gamma_{\rm prep}=|\varepsilon|$, $20$\,mK) & $+0.65$\\
3. Ramp to $\Gamma=0.1|\varepsilon|$ (duration $10$) & $+0.65$\\
4. Move to $\phi_{\rm idle}=\pi$ (duration $3$), & \\
\quad excursion (duration $10$), slow current & $+0.95$\\
5. Finite time average, $\tau_{\rm av}=2\pi\hbar/|\varepsilon|$ & $+1.27$\\
\end{tabular}
\end{ruledtabular}
\end{table}

We now combine the preparation, the excursion, and the finite time average at $\Gamma=0.1|\varepsilon|$ and $|\varepsilon|=10\,\mu$eV (see Table~\ref{tab:protocol}). The ASQ pair relaxes into the thermal state at $\phi_1=\pi-\aso/2$ with the coupling $\Gamma_{\rm prep}=|\varepsilon|$, at an electron temperature of $20$\,mK, which gives the polarization factor $0.95$. After the coupling is ramped to $\Gamma=0.1|\varepsilon|$ in $10\,\hbar/|\varepsilon|$, the phase difference is moved to $\phi_{\rm idle}=\pi$ in $3\,\hbar/|\varepsilon|$, then taken to the probe phase in $T=10\,\hbar/|\varepsilon|$, and the current is averaged with $\tau_{\rm av}=2\pi\hbar/|\varepsilon|$. The populations of $|T_\pm\rangle$ carry no current at any order and enter only through their thermal weight. The frozen state asymmetry of $0.69$\,pA is reduced to $0.65$\,pA by the thermal population. The subsequent move and excursion, including the geometric phase, increase it to $0.95$\,pA in the slow current and to $1.27$\,pA in the finite time average, with $I_c^++|I_c^-|\approx91$\,pA.

The sign of the signal is set by the prepared state. At zero temperature, preparing the time-reversed state at $\phi_1=\pi+\aso/2$ gives $-1.52$\,pA, compared with $+1.35$\,pA for $\phi_1=\pi-\aso/2$, whereas relaxation into the time-reversal invariant ground state at $\phi_1=\pi$ gives only $+0.04$\,pA. The two time-reversed preparations differ in magnitude, since time reversal maps a phase protocol $\phi(t)$ onto $-\phi(-t)$, such that a protocol of finite duration is not itself time-reversal invariant. The part of the signal that reverses sign with the prepared state is $+1.44$\,pA, whereas the part that does not is $-0.08$\,pA, comparable to the $+0.04$\,pA of the time-reversal invariant preparation. The protocol, from leaving $\phi_1$ to the end of the average, lasts $19\,\hbar/|\varepsilon|\approx1.3$\,ns, which is short compared with the spin coherence times of tens of nanoseconds measured for single ASQs~\cite{Hays2021}, although the coherence time of the pair at $\phi=\pi$, set by fluctuations of $\delta E(\pi)$, is not known.

\subsection{Complete protocol at larger coupling}\label{sec:complete03}

We repeat the complete protocol at $\Gamma=0.3|\varepsilon|$, near the largest coupling at which the excursion window spans a factor of two (see Sec.~\ref{sec:excursion}), with $|\varepsilon|=10\,\mu$eV and $\aso=\pi/2$, which gives $J\approx0.9\,\mu$eV, $2eJ/\hbar\approx438$\,pA, and $I_J\approx39$\,pA. The frozen state asymmetry of $|{\downarrow\uparrow}\rangle$ is $39$\,pA, with $\eta\approx5.1\%$ [see Fig.~2(b)]. The preparation at $\Gamma_{\rm prep}=|\varepsilon|$ and the ramp are as in Table~\ref{tab:protocol}, with a ramp fidelity of $0.999997$. In contrast to $\Gamma=0.1|\varepsilon|$, the move from $\phi_1$ to $\phi_{\rm idle}=\pi$ must be sudden compared with the spin dynamics, since $\delta E(\pi)$ is approximately nine times larger. A sudden switch leaves $1.1\%$ of the population in the excited charge state, whereas a move of duration $3\,\hbar/|\varepsilon|$ reduces the subsequent asymmetry of the slow current by approximately $43\%$ to $94\%$ for excursions of $6$ to $12\,\hbar/|\varepsilon|$.

After a sudden move and an excursion of $T=(5\text{--}8)\,\hbar/|\varepsilon|$, i.e., approximately $0.3$ to $0.5$\,ns, the slow current gives an asymmetry of $59$ to $62$\,pA at an electron temperature of $20$\,mK and $63$ to $66$\,pA at zero temperature. These values are within approximately $6\%$ of the value for ideal adiabatic transport at the same coupling, $62$\,pA (see Sec.~\ref{sec:geo}). At zero temperature, preparing the time-reversed state gives $-64$ to $-67$\,pA, and relaxation into the time-reversal invariant ground state at $\phi_1=\pi$ gives $+5$ to $+6$\,pA, i.e., approximately $9\%$ of the signal.

At $\Gamma=0.3|\varepsilon|$, no averaging time satisfies $\hbar/|\varepsilon|\ll\tau_{\rm av}\ll\hbar/\Gamma\approx3.3\,\hbar/|\varepsilon|$: the finite time average with $\tau_{\rm av}=2\pi\hbar/|\varepsilon|$ gives $137$ to $145$\,pA at $20$\,mK, approximately twice the slow current. At the same temperature, the time-reversal invariant preparation gives $+21$ to $+23$\,pA, whereas the part of the asymmetries of the two product states that does not reverse sign with the state is only $+2$ to $+8$\,pA. Only the slow current therefore gives a meaningful asymmetry here.

At $\Gamma=0.2|\varepsilon|$, with the same $|\varepsilon|$ and $\aso$, we find $J\approx0.4\,\mu$eV and $I_J\approx7.8$\,pA. The frozen state asymmetry of $|{\downarrow\uparrow}\rangle$ is $9.6$\,pA, with $\eta\approx2.6\%$, and the excursion window is $T=(6.5\text{--}12.8)\,\hbar/|\varepsilon|$. As at $\Gamma=0.3|\varepsilon|$, no averaging time satisfies $\hbar/|\varepsilon|\ll\tau_{\rm av}\ll\hbar/\Gamma=5\,\hbar/|\varepsilon|$, and we therefore evaluate the slow current. For excursions of $T=(7\text{--}12)\,\hbar/|\varepsilon|$ at $20$\,mK, a sudden move to $\phi_{\rm idle}=\pi$ gives $15$ to $16$\,pA, and a move of duration $3\,\hbar/|\varepsilon|$ gives $11$ to $12$\,pA. At zero temperature, the time-reversal invariant preparation gives approximately $+1$\,pA, i.e., at most approximately $10\%$ of the signal.

\section{Numerical time evolution}\label{sec:numerics}

For Fig.~4, we integrate the Schr\"odinger equation of Eq.~(2) in the $M=0$ sector, spanned by $|0\rangle$, $|S\rangle$, and $|T_0\rangle$, for the phase excursion $\phi(t)=\phi_{\rm idle}+(\phi-\phi_{\rm idle})[t/T-\sin(2\pi t/T)/2\pi]$, which starts and ends with zero velocity. The initial state is the dressed state $W(\pi)|{\downarrow\uparrow}\rangle$, or $W(\pi)|{\uparrow\downarrow}\rangle$ for the time-reversed state. At the end of the excursion, we obtain the slow current by discarding the off-diagonal elements of the density matrix between the low energy states and the excited state of Eq.~\eqref{eq:app_block} in the eigenbasis at the probe phase, while keeping those within the low energy manifold. This removes the charge oscillations at the frequency $2|\varepsilon|/h$ and is not a model of a detector. The probe phases cover $0\leq\phi\leq2\pi$, such that each is reached from $\phi_{\rm idle}=\pi$ by an excursion of at most $\pi$. The critical currents $I_c^\pm$ are the extrema of the resulting CPR. A time step of $0.05\,\hbar/|\varepsilon|$ gives converged results. The excursion window of Sec.~\ref{sec:excursion} was determined on $41$ logarithmically spaced durations $T\in[2,100]\,\hbar/|\varepsilon|$, which differ by a factor of $1.1$ and set the resolution of the widths quoted there.

The same integration gives the numbers quoted in Sec.~\ref{sec:prep}. For the ramp of $\Gamma$ from $\Gamma_{\rm prep}=|\varepsilon|$ to $0.1|\varepsilon|$ at $\phi_1=\pi-\aso/2$, starting from the ground state, the fidelity with the dressed state $W(\phi_1)|{\downarrow\uparrow}\rangle$ at the final coupling is $0.87$, $0.97$, and $0.99999$ for ramps of duration $1$, $3$, and $10\,\hbar/|\varepsilon|$, respectively. For the finite time average of Eq.~\eqref{eq:Iavg}, we expand the state at the end of the excursion in the eigenbasis at the probe phase, $|\Psi(t)\rangle=\sum_kc_ke^{-iE_kt/\hbar}|k\rangle$, such that
\begin{equation}
\bar I(\phi)=\frac{2e}{\hbar}\sum_{kl}c_k^*c_l\langle k|\partial_\phi H_{\rm eff}|l\rangle\,\tilde K\big[(E_k-E_l)/\hbar\big],
\end{equation}
where $\tilde K(\omega)=\int_0^{\tau_{\rm av}}dt\,K(t)e^{i\omega t}$ is evaluated in closed form. The slow current corresponds to $\tilde K=1$ within the low energy manifold and $\tilde K=0$ between the manifold and the excited state. For the complete protocol, we integrate the coupling ramp, the move to $\phi_{\rm idle}$, and the probe excursion with the same smooth profile, starting from each of the two low energy eigenstates of the $M=0$ sector at $\phi_1$ and $\Gamma_{\rm prep}$. Since the averaged current is linear in the initial state, the CPR of the thermal state is the Boltzmann weighted sum of these two CPRs, with the weights of $|T_\pm\rangle$, which carry no current, included in the normalization. The critical currents are obtained on $145$ probe phases with parabolic refinement of the extrema.

\bibliography{refs}